\documentclass[conference]{IEEEtran}

\usepackage[T1]{fontenc}
\usepackage[nocompress]{cite}
\usepackage{amsmath,amssymb}
\usepackage{graphicx}
\usepackage{booktabs}
\usepackage{array}
\usepackage{tabularx}
\usepackage{xcolor}
\usepackage{tikz}
\usepackage[hidelinks]{hyperref}
\usetikzlibrary{arrows.meta,positioning,fit,shapes.geometric,calc}
\usepackage{url}

\newcommand{\Executor}{\mathcal{E}}

\makeatletter
\newenvironment{inlinetable}{\par\smallskip\noindent\begin{minipage}{\columnwidth}\def\@captype{table}}{\end{minipage}\par\vspace{3pt}}
\makeatother

\definecolor{evoblue}{HTML}{E8F1FB}
\definecolor{evoblueedge}{HTML}{2B6CB0}
\definecolor{xg_edit}{HTML}{0000FF}
\definecolor{evogreen}{HTML}{EAF7EE}
\definecolor{evogreenedge}{HTML}{2F855A}
\definecolor{evoorange}{HTML}{FFF2E2}
\definecolor{evoorangeedge}{HTML}{C05621}
\definecolor{evopurple}{HTML}{F1ECFA}
\definecolor{evopurpleedge}{HTML}{6B46C1}
\definecolor{evored}{HTML}{FCE8E6}
\definecolor{evorededge}{HTML}{C53030}
\definecolor{evogray}{HTML}{F4F5F7}

\title{EvoPart-Agent: Artifact-Grounded Agentic Refinement for Multi-Fidelity 3D-IC Partitioning}

\author{\IEEEauthorblockN{Haoyu Wang\IEEEauthorrefmark{1}, Zixuan Li\IEEEauthorrefmark{1}, Fan Hu\IEEEauthorrefmark{1}\IEEEauthorrefmark{2}, Xinyue Wu\IEEEauthorrefmark{1}, Xiaotian Zhao\IEEEauthorrefmark{1}, and Xinfei Guo\IEEEauthorrefmark{1}\IEEEauthorrefmark{2}\IEEEauthorrefmark{3}}
\IEEEauthorblockA{\IEEEauthorrefmark{1}Global College, Shanghai Jiao Tong University, Shanghai, China}
\IEEEauthorblockA{\IEEEauthorrefmark{2}Shanghai Institute of Semiconductor Innovation (SISI), Shanghai, China}
\thanks{\IEEEauthorrefmark{3}Corresponding author.}
}
\IEEEoverridecommandlockouts
\IEEEaftertitletext{\vspace{12pt}}

\begin{document}
\AddToHookNext{shipout/foreground}{%
  \put(0,-25){\makebox[\paperwidth][c]{%
    \parbox{0.88\paperwidth}{\centering\normalfont\fontsize{8}{9.5}\selectfont
      This work has been submitted to the IEEE for possible publication.\\
      Copyright may be transferred without notice, after which this version may no longer be accessible.}}}%
}
\flushbottom
\bstctlcite{IEEEexample:BSTcontrol}
\maketitle

\begin{abstract}
Refining logic-to-tier assignments in three-dimensional integrated circuits (3D ICs) requires optimizing physical quality beyond structural cut objectives. Structural proxies are inexpensive but offer limited physical fidelity, whereas detailed evaluation incurs substantial computational cost. The challenge is to identify promising edits and use physical feedback to guide subsequent search.
We present EvoPart-Agent, an artifact-grounded agent whose large language model (LLM) makes design-specific decisions by adapting expert strategies to circuit structure and measured feedback.
Multi-fidelity evaluation screens candidate refinements before legalization. Acceptance requires legality and objective improvement; an independently validated rule-update interface is designed to support cross-search reuse.
Across seven development designs, each with four baseline partitions, EvoPart-Agent reduces post-legalization bistratal half-perimeter wirelength (BiHPWL) by an average of 1.849\%, outperforming standalone LLM, random-search, and fixed-heuristic controls.
Best-of-four selection reduces BiHPWL by 1.171\% over the best classical initializer, exceeding both strong refinement baselines.
Post-route mean improvements over corresponding initial partitions are 0.729\% in routed wirelength, 5.627\% in worst negative setup slack, and 11.528\% in total negative setup slack.
\end{abstract}

\linespread{0.9}

\section{Introduction}
Three-dimensional integration expands the physical-design space of integrated circuits, but realizing its benefits depends on assigning logic to tiers without compromising downstream placement and routing. Tier partitioning is therefore not merely a structural optimization: a favorable cut must translate into a favorable physical implementation.
Cut quality alone does not guarantee good routed wirelength or timing.

Fiduccia--Mattheyses (FM)~\cite{fiduccia1982fm}, hMETIS~\cite{karypis1999hmetis}, and KaHyPar~\cite{schlag2022kahypar} efficiently optimize structural objectives. Bistratal placement~\cite{liao2024bistratal} and Open3DBench~\cite{shiopen3dbench} expose physical consequences, with DREAMPlace~\cite{lin2019dreamplace} accelerating placement. Physical evaluation reveals these effects but limits candidate coverage. ChatEDA~\cite{wuchateda} demonstrates tool coordination; partition refinement must map circuit context and measurements to the next edit's region, operator, and scope.

In this paper, we propose EvoPart-Agent, an artifact-grounded agent for three-dimensional integrated circuit (3D-IC) partition refinement. Its LLM selects design-specific edits from circuit structure, expert rules, and measured physical feedback; a budgeted controller screens candidates from cut checks through placement and timing/congestion analysis, then legalizes and accepts only a legal BiHPWL improvement over a measured fallback.

Our contributions are threefold:
\begin{list}{$\bullet$}{\setlength{\leftmargin}{1em}\setlength{\topsep}{2pt}\setlength{\itemsep}{1pt}\setlength{\parsep}{0pt}}
\item \textbf{Artifact-grounded, workflow-compatible agent.} The framework adapts expert strategies to design-specific artifacts and feedback, enabling LLM tool use through typed interfaces to existing partitioners and evaluators. These interfaces support seamless integration into academic and industrial electronic design automation (EDA) flows.
\item \textbf{Budget-aware multi-fidelity verification.} The controller progressively narrows candidates from inexpensive cut-based screening to placement with timing/congestion evidence, then legalization. This concentrates costly evaluations on promising edits while retaining legal fallbacks.
\item \textbf{Multi-design, multi-stage evaluation.} Seven designs and four initializers cover 28 pairs, mechanism controls, and two strong refinement baselines. Results support framework effectiveness, higher mean BiHPWL gains than strong baselines, and post-route improvements in wirelength, worst negative slack (WNS), and total negative slack (TNS).
\end{list}

\begin{figure*}[t]
\centering
\includegraphics[width=0.94\textwidth]{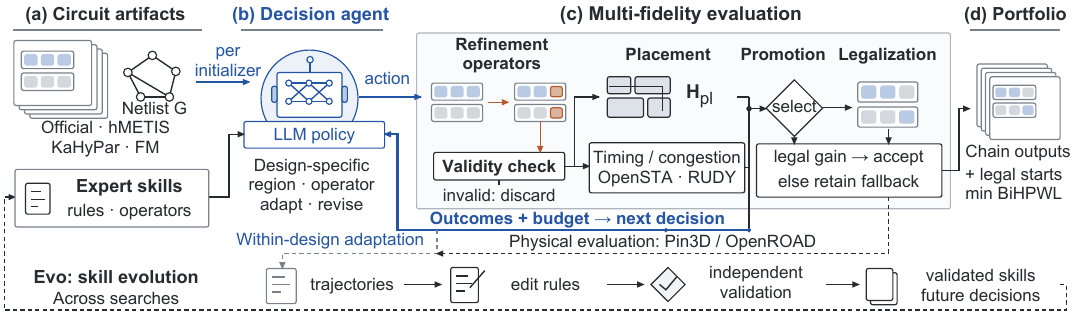}
\caption{EvoPart-Agent's feedback loop and skill-update interface. Each initializer defines an independent search chain. Official denotes the adapted Open3DBench baseline. Circuit-grounded actions and measured outcomes drive design-specific decisions (blue); the physical-feedback controller governs promotion and acceptance. Rule edits require independent validation before reuse. A single chain or multi-chain portfolio returns one legal partition.}
\label{fig:method}
\end{figure*}

\section{Related Work}
\textbf{Physical Design Refinement.}
Refinement preserves useful structure in partitions~\cite{bustany2022specpart} and macro layouts~\cite{pu2024incremacro},~\cite{xue2024macroregulator}. Physical quality also depends on connectivity~\cite{zhao2024standardcells}, heterogeneous tier constraints~\cite{zhao2025analytical3d}, and cross-tier paths~\cite{huangsnake3d}. Accordingly, parameter tuning~\cite{agnesina2023autodmp} and timing-driven placement~\cite{liao2022dreamplace4} incorporate implementation quality into search. DOPP~\cite{wangdopp} extends physical guidance to partition selection through sampling and a local surrogate. EvoPart-Agent complements this work by adapting 3D-IC tier-partition refinement to circuit artifacts and measured physical feedback.

\textbf{Language-Guided Optimization.}
Physical evaluation measures consequences but does not itself select actions. Language models supply this decision layer through tool control~\cite{wuchateda}, flow tuning~\cite{ghoseorfs},~\cite{xuratuner}, and physical-design state search~\cite{ren2027agenticpd}. They also evolve placement~\cite{yao2025evoplace}, synthesis~\cite{yuselfevolved}, and search heuristics~\cite{romera2024funsearch},~\cite{liu2024eoh}. Intermediate feedback grounds this adaptation in stagewise design~\cite{lu2026evostage} and routing-informed objectives~\cite{chen2026coevopr}; structured interfaces support reliable interaction with the underlying tools~\cite{deng2026rtlgds}.

\textbf{Feedback and Reusable Skills.}
Feedback must then inform subsequent decisions. Observation--action loops~\cite{yao2023react}, planning~\cite{erdogan2025planact}, and search~\cite{zhoulats} organize this process. Reflection~\cite{shinn2023reflexion} and experience extraction~\cite{zhao2024expel} convert outcomes into guidance. Skill libraries~\cite{wang2023voyager},~\cite{lou2026lego} retain guidance beyond one trajectory, while evaluated prompt~\cite{agrawal2026gepa} and skill updates~\cite{yang2026skillopt} enable cross-task revision.

EvoPart-Agent combines these ideas by grounding LLM-selected 3D-IC tier-partition edits in circuit artifacts and measured physical feedback. Its validator-gated interface supports expert-rule revision across searches; the experiments here evaluate within-search refinement, but do not separately evaluate cross-search skill reuse.

\section{Artifact-Grounded Refinement Agent}
For 3D-IC tier partitioning, EvoPart-Agent couples design-specific tool use with deterministic verification (Fig.~\ref{fig:method}). The LLM adapts expert strategies from artifacts and feedback; the controller manages evaluation budgets and legal acceptance.
\subsection{Physical Objective and Artifact State}
We minimize post-legalization BiHPWL under structural constraints and fixed budgets. For 3D-IC partitions, BiHPWL captures within- and cross-tier pin geometry~\cite{liao2024bistratal} omitted by cut size and provides physical feedback at placement cost. In netlist hypergraph $G=(V,E,w)$, $V$, $E$, and $w$ denote circuit objects, nets, and structural-ranking weights. Partition $p:V\!\rightarrow\!\mathcal T$ assigns objects to bottom/top tiers $\mathcal T=\{\mathrm b,\mathrm t\}$. At evaluation stage $f$, pin locations $X_f(p)$ define unweighted BiHPWL:
\begin{equation}
H_f(p)=\sum_{e\in E}\sum_{d\in\{x,y\}}
\max\{s_d(e),\,\sum_{t\in\mathcal T}s_d(e_t)\},
\label{eq:bihpwl}
\end{equation}
Here $e_t$ contains net $e$'s tier-$t$ pins; $s_d$ is their span along coordinate $d\in\{x,y\}$, zero if empty. Split nets assume an unconstrained shared hybrid-bonding terminal (HBT); unsplit nets reduce to half-perimeter wirelength (HPWL).

Cut-based screening preserves search breadth; placement ($\mathrm{pl}$) with parallel timing/congestion analysis guides revision. Legalization ($\mathrm{leg}$) verifies the finalist before selective routing (Fig.~\ref{fig:method}(c)). Their BiHPWL values are $H_{\mathrm{pl}}$ and $H_{\mathrm{leg}}$. In round $r$, initializer chain $a$ receives observation
\begin{equation}
o_{a,r}=\Phi(G,p_a^0,\mathcal P_{a,r},\mathcal K,\mathcal D_{a,<r},b_{a,r}),
\label{eq:observation}
\end{equation}
Observation $o_{a,r}$ combines netlist $G$, initial partition $p_a^0$, permitted parents $\mathcal P_{a,r}$, expert rules $\mathcal K$ (Fig.~\ref{fig:method}(a)), prior physical measurements $\mathcal D_{a,<r}$, and remaining stage budgets $b_{a,r}$.

\subsection{Design-Specific Tool Use and Reflection}
The LLM policy $\pi_\theta$ (Fig.~\ref{fig:method}(b)), with model parameters $\theta$, maps $o_{a,r}$ to proposal $q_{a,r}=\pi_\theta(o_{a,r})=(p,\Omega,\tau,\eta,\rho)$: permitted parent, edit region, operator family, bounded parameters, and candidate priority, respectively. Abstention or invalid proposals produce no candidates.

Tools expose moves, matched exchanges, bounded large-neighborhood search (LNS), and expert-guided refinement operators. $\operatorname{Expand}$ generates edits $u$. Deterministic executor $\Executor$ applies them to parent $p$, forming candidate set
\begin{equation}
\mathcal C_{a,r}=
\operatorname{Unique}\{\,\Executor(p,u):
u\in\operatorname{Expand}(q_{a,r}),\ \chi_{\mathrm{str}}(p,u)=1\,\}.
\label{eq:candidates}
\end{equation}
$\operatorname{Unique}$ removes duplicate partitions; binary predicate $\chi_{\mathrm{str}}$ enforces fixed-object, balance, cut, and cardinality constraints. Round cap $\beta_r$ includes rejected and duplicate checks. Cut, balance, and edit-size coverage combine with model priorities for shortlisting.

Each round's shortlisted evaluations add placement, timing, and congestion artifacts to $\mathcal D_a$ before the next observation. The LLM uses this feedback to revise the parent, operator, or scope; expert library $\mathcal K$ remains fixed.

\subsection{Budgeted Verification and Legal Acceptance}
At round $r$, $b_{a,r}$ collects remaining budgets $b_{a,s}=B_{a,s}-n_{a,s}$ for stages $s\in\{\mathrm{check},\mathrm{pl},\mathrm{leg}\}$ (structural checking, placement, legalization), with usage $n_{a,s}\leq B_{a,s}$. Placement shortlist $\mathcal S_{a,r}\subseteq\mathcal C_{a,r}$ satisfies $|\mathcal S_{a,r}|\leq\min\{\kappa_r,b_{a,\mathrm{pl}}\}$ with round cap $\kappa_r$; at most one finalist is legalized.

Timing constraints qualify placement gains. For evaluated candidates $\mathcal M_a$, $W,T$ denote OpenSTA WNS and TNS~\cite{opensta2026}, and $R$ denotes Rectangular Uniform wire DensitY (RUDY)~\cite{spindler2007rudy} routing demand. Eligible candidates are
\begin{equation}
\begin{aligned}
\mathcal Q_a=\{c\in\mathcal M_a:\;& H_{\mathrm{pl}}(c)<H_{\mathrm{pl}}(p_a^0),\ \chi_{\mathrm{eval}}(c)=1,\\
                  & W(c)\geq\tau_W,\ T(c)\geq\tau_T\},
\end{aligned}
\label{eq:eligible}
\end{equation}
Binary indicator $\chi_{\mathrm{eval}}=1$ requires structural feasibility, placement of the proposed assignment, and finite auxiliary measurements in the baseline timing context. Minimum acceptable slacks $\tau_W,\tau_T$ follow predefined limits; otherwise $\tau_W=\min\{W(p_a^0),0\}$ and similarly for $T$. With nonempty $\mathcal Q_a$ and remaining budget, nominate candidate
\begin{equation}
\hat{c}_a=\operatorname*{arg\,min}_{c\in\mathcal Q_a}
             (H_{\mathrm{pl}}(c),R(c),\operatorname{id}(c))
\label{eq:nominate}
\end{equation}
lexicographically, with deterministic candidate key $\operatorname{id}(c)$. Each chain retains a measured legal fallback $p_a^{\rm fb}$; its final output is
\begin{equation}
p_a^{\rm out}=
\begin{cases}
\hat{c}_a,& L(\hat{c}_a)=1,\
 H_{\mathrm{leg}}(\hat{c}_a)<H_{\mathrm{leg}}(p_a^{\rm fb}),\\
p_a^{\rm fb},&\text{otherwise},
\end{cases}
\label{eq:commit}
\end{equation}
where binary indicator $L(p)=1$ requires both-tier legality and evaluation of the proposed assignment. Timing gates eligibility, BiHPWL ranks candidates, and congestion breaks ties. Algorithm~1 separates feedback-driven search (lines~4--9) from verified acceptance or fallback (lines~11--14).

\par\smallskip\noindent
\begin{minipage}{\columnwidth}
\hrule\vspace{3pt}
\textbf{Algorithm 1}\quad Artifact-grounded refinement agent
\vspace{2pt}\hrule\vspace{3pt}
\footnotesize
\raggedright
\textbf{Input:} netlist $G$; initializers with measured baselines and legal fallbacks; expert library $\mathcal K$; policy $\pi_\theta$; fixed configurations and budgets $B_{a,s}$.\\
\textbf{Output:} one measured legal partition $p^\star$.
\begin{tabularx}{\linewidth}{@{}r@{\quad}X@{}}
1 & \textbf{for each} initializer $a$ \textbf{do}\\
2 & \quad Initialize admissible parents $\mathcal P_{a,1}$, $\mathcal D_a,\mathcal M_a\gets\emptyset$, $b_{a,s}\gets B_{a,s}$, $p_a^{\rm out}\gets p_a^{\rm fb}$.\\
3 & \quad \textbf{for} scheduled round $r$ \textbf{while} check and placement budgets remain \textbf{do}\\
4 & \qquad Observe: assemble $o_{a,r}$ from design artifacts and preceding-round history $\mathcal D_{a,<r}$.\\
5 & \qquad Decide: $q_{a,r}\gets\pi_\theta(o_{a,r})$; if abstained or invalid, record outcome and \textbf{continue}.\\
6 & \qquad Execute (\ref{eq:candidates}) within $\min\{\beta_r,b_{a,\mathrm{check}}\}$ attempts; debit checks.\\
7 & \qquad Shortlist $\mathcal S_{a,r}\subseteq\mathcal C_{a,r}$ with $|\mathcal S_{a,r}|\leq\min\{\kappa_r,b_{a,\mathrm{pl}}\}$.\\
8 & \qquad Evaluate $\mathcal S_{a,r}$ for placement, timing, and congestion; debit calls, including failures.\\
9 & \qquad Update $\mathcal M_a$ and artifact history $\mathcal D_a$; refresh $\mathcal P_{a,r+1}$ before the next model call; keep $\mathcal K$ fixed.\\
10 & \quad \textbf{end for}\\
11 & \quad Form the eligible set $\mathcal Q_a$ by (\ref{eq:eligible}).\\
12 & \quad \textbf{if} $\mathcal Q_a\ne\emptyset$ and legalization budget remains \textbf{then}\\
13 & \qquad Select by (\ref{eq:nominate}); legalize and debit the call; set $p_a^{\rm out}$ by (\ref{eq:commit}).\\
14 & \quad \textbf{end if} \hfill\emph{Otherwise the fallback remains.}\\
15 & \quad Record the final partition, trajectory, measurements, and cost.\\
16 & \textbf{end for}; \textbf{return} portfolio selection (\ref{eq:portfolio}).
\end{tabularx}
\vspace{3pt}\hrule
\end{minipage}
\par\smallskip

\subsection{Portfolio Selection and Skill Reuse}
For one or more initializer chains, $\mathcal F$ collects legal outputs and legal initializers. Selection returns one measured partition (Fig.~\ref{fig:method}(d)):
\begin{equation}
p^\star=\operatorname*{arg\,min}_{p\in\mathcal F}H_{\mathrm{leg}}(p).
\label{eq:portfolio}
\end{equation}
\textbf{Baseline-retention property.}
Assume at least one legal initializer, a fixed evaluator, and selection by (\ref{eq:portfolio}). Then $L(p^\star)=1$ and
\begin{equation}
H_{\mathrm{leg}}(p^\star)\leq\min_{a:L(p_a^0)=1} H_{\mathrm{leg}}(p_a^0).
\label{eq:retention}
\end{equation}
\emph{Proof.} All members of $\mathcal F$ are legal, including every legal initializer; minimizing over this set gives (\ref{eq:retention}).

Between searches, the ``Evo'' interface supports SkillOpt-inspired knowledge revision~\cite{yang2026skillopt}. Trajectories motivate revised library $\widehat{\mathcal K}$, activated when independent validator $V_{\rm ind}(\widehat{\mathcal K},\mathcal K)$ returns $\mathsf{accept}$.

\begin{table*}[t]
\centering
\caption{Post-legalization BiHPWL of classical initializers and EvoPart-Agent portfolios ($10^6\,\mu\mathrm{m}$; lower is better).}
\label{tab:main-results}
\fontsize{8.2}{9.2}\selectfont
\renewcommand{\arraystretch}{1.08}
\setlength{\tabcolsep}{2.1pt}
\begin{tabular*}{\textwidth}{@{\extracolsep{\fill}}lcccccccc@{}}
\toprule
& \multicolumn{2}{c}{\textbf{Design size}} & \multicolumn{4}{c}{\textbf{Classical initializers}} & \multicolumn{2}{c}{\textbf{EvoPart-Agent}} \\
\cmidrule(lr){2-3}\cmidrule(lr){4-7}\cmidrule(l){8-9}
Design & Cells & Nets & Official & hMETIS~\cite{karypis1999hmetis} & KaHyPar~\cite{schlag2022kahypar} & FM~\cite{fiduccia1982fm} & Best & Gain \\
\midrule
\textnormal{ariane133} & 158,000 & 189,000 & \textbf{4.394033} & 4.821791 & 4.842742 & 35.065079 & \textbf{4.394033} & $0.000\%$ \\
\textnormal{ariane136} & 163,000 & 194,000 & 4.204141 & 4.311010 & 4.677005 & 25.932453 & \textbf{4.135633} & $+1.630\%$ \\
\textnormal{bp\_fe} & 32,000 & 39,000 & 1.132487 & 1.072280 & 1.139836 & 3.332239 & \textbf{1.069913} & $+0.221\%$ \\
\textnormal{bp\_be} & 50,000 & 61,000 & 2.110528 & 1.994419 & 1.918221 & 6.268614 & \textbf{1.911480} & $+0.351\%$ \\
\textnormal{bp\_multi} & 146,000 & 168,000 & 3.065767 & 3.009695 & 3.009695 & 13.840581 & \textbf{2.917998} & $+3.047\%$ \\
\textnormal{black\_parrot} & 298,000 & 339,000 & 4.966208 & \textbf{4.633955} & 4.857328 & 27.946180 & \textbf{4.633955} & $0.000\%$ \\
\textnormal{swerv\_wrapper} & 102,000 & 118,000 & 2.917964 & 2.941512 & 3.043854 & 9.951638 & \textbf{2.831917} & $+2.949\%$ \\
\bottomrule
\end{tabular*}
\par\vspace{5pt}

{\raggedright\scriptsize Cells and nets are published Open3DBench~\cite{shiopen3dbench} counts rounded to thousands. Official denotes the adapted Open3DBench baseline. Bold marks row minima, including ties. Best denotes one legal best-of-four partition; Gain is relative to the best classical initializer.\par}
\end{table*}

\section{Evaluation}
\subsection{Benchmarks and Evaluation Protocol}
We evaluate seven Open3DBench~\cite{shiopen3dbench} designs implemented as logic-on-logic 3D ICs (Table~\ref{tab:main-results}). Adapted Taiwei-3D-Eval~\cite{jiang2026benchmarking} implements Pin3D through OpenROAD~\cite{kahng2021openroad} placement, legalization, and routing. The flow uses Nangate45 3D libraries and preserves input instance identities and tier assignments. Post-legalization BiHPWL~\cite{liao2024bistratal} evaluates 3D-IC tier-partition refinement; post-route metrics assess routed wirelength and timing. WNS/TNS use max-delay summaries. The 1.17-million-instance \textnormal{bp\_quad} exceeds available resources.

Evaluation uses a server with Python~3.10.20, 64 CPU threads, 503\,GiB RAM, and two 24\,GiB GPUs; Qwen uses one GPU. EvoPart-Agent uses Claude Opus~5.5~\cite{anthropic2026models}. It and both standalone Claude controls use maximum reasoning effort.

Methods share initial partitions, with at most one final legalization per initializer. EvoPart-Agent uses two decision rounds per initializer, with first-round physical measurements guiding the second. Model inference, validity checking, placement, timing/congestion analysis, and legalization together take substantially less time than subsequent detailed routing.

Initializers comprise adapted Open3DBench partitions (Official) and hMETIS, KaHyPar, and FM outputs. We select complementary refinement baselines: KaHyPar~\cite{schlag2022kahypar} improves existing partitions through multilevel V-cycles, while SpecPart~\cite{bustany2022specpart} explores global structure through supervised spectral embedding and clustering. These baselines test whether physical feedback improves upon strong cut-driven search. We use SpecPart's hMETIS branch to partition the clustered hypergraph, retaining spectral guidance without an integer-programming solver dependency; this variant is labeled SpecPart (clustered). Retained initializers contribute zero gain.

For design $d$ and initializer $a$, $p_{d,a}^{0}$ and $p_{d,a}^{m}$ denote initial and method-$m$ output partitions. Percentage gains per initializer and after best-initializer selection ($\star$) are
\begin{equation}
\begin{aligned}
g_{d,a}^{m}&=100\!\left(1-\frac{H_{\mathrm{leg}}(p_{d,a}^{m})}
                                  {H_{\mathrm{leg}}(p_{d,a}^{0})}\right),\\
g_{d,\star}^{m}&=100\!\left(1-\frac{\min_a H_{\mathrm{leg}}(p_{d,a}^{m})}
                                     {\min_a H_{\mathrm{leg}}(p_{d,a}^{0})}\right).
\end{aligned}
\label{eq:gains}
\end{equation}
For benchmark set $\mathcal B$ and initializer set $\mathcal I$, with $|\cdot|$ denoting set size, the pairwise and portfolio means are
\begin{equation}
\begin{aligned}
\bar g_{\rm pair}^{m}
&=\frac{1}{|\mathcal B|\,|\mathcal I|}
\sum_{d\in\mathcal B}\sum_{a\in\mathcal I}g_{d,a}^{m},\\
\bar g_{\rm best}^{m}
&=\frac{1}{|\mathcal B|}\sum_{d\in\mathcal B}g_{d,\star}^{m}.
\end{aligned}
\label{eq:aggregation}
\end{equation}
The pairwise mean tests refinement across starts (Table~\ref{tab:selector-phce}). The portfolio mean tests gains beyond the best classical start (Tables~\ref{tab:main-results} and~\ref{tab:best4-summary}). Designs receive equal weight.

\subsection{Gains Beyond Classical Initializers}
EvoPart-Agent improves five design-level optima and matches two, averaging $1.171\%$ over the best classical solutions (Table~\ref{tab:main-results}). The best initializer varies among Official, hMETIS, and KaHyPar, testing refinement beyond complementary classical strengths.
The largest portfolio reductions are $3.047\%$ on \textnormal{bp\_multi} and $2.949\%$ on \textnormal{swerv\_wrapper}. On \textnormal{ariane133} and \textnormal{black\_parrot}, EvoPart-Agent improves individual partitions and matches the best classical solution at the portfolio level.

\subsection{Framework and Decision Mechanisms}
Table~\ref{tab:selector-phce} provides mechanism-oriented comparisons with a common final-legalization cap per initializer: standalone Claude Opus~\cite{anthropic2026models,anthropic2026opus5} evaluates agent orchestration beyond direct LLM proposals, random search evaluates informed action selection, and fixed expert rules provide a non-adaptive domain-knowledge control. EvoPart-Agent leads Opus~5.5, random search, and fixed rules by $0.824$, $0.431$, and $0.954$ percentage points, respectively. These comparisons evaluate the combined EvoPart-Agent pipeline; they do not isolate individual component effects.

\begin{inlinetable}
\centering
\caption{Framework and decision controls: initializer-relative BiHPWL gain.}
\label{tab:selector-phce}
\fontsize{8}{9}\selectfont
\renewcommand{\arraystretch}{1.0}
\setlength{\tabcolsep}{3pt}
\begin{tabularx}{\columnwidth}{@{}>{\raggedright\arraybackslash}Xcc@{}}
\toprule
Method & Mean gain & Rank \\
\midrule
EvoPart-Agent & $\mathbf{+1.849\%}$ & \textbf{1} \\
Random search & $+1.418\%$ & 2 \\
Claude Opus 5.5 & $+1.025\%$ & 3 \\
Expert heuristic & $+0.895\%$ & 4 \\
Qwen3.5-4B & $+0.863\%$ & 5 \\
Claude Opus 5 & $+0.511\%$ & 6 \\
\bottomrule
\end{tabularx}
\par\vspace{5pt}
{\raggedright\scriptsize Mean BiHPWL reduction over 28 design--initializer pairs; retained initializers contribute zero. Higher is better.\par}
\end{inlinetable}

\begin{inlinetable}
\centering
\caption{Best-of-four solution quality against refinement baselines.}
\label{tab:best4-summary}
\fontsize{8}{9}\selectfont
\renewcommand{\arraystretch}{1.0}
\setlength{\tabcolsep}{3pt}
\begin{tabularx}{\columnwidth}{@{}>{\raggedright\arraybackslash}Xcc@{}}
\toprule
Method & Mean gain & Rank \\
\midrule
EvoPart-Agent & $\mathbf{+1.171\%}$ & \textbf{1} \\
Claude Opus 5.5 & $+0.756\%$ & 2 \\
Claude Opus 5 & $+0.662\%$ & 3 \\
SpecPart (clustered) & $+0.467\%$ & 4 \\
KaHyPar refinement & $+0.216\%$ & 5 \\
Qwen3.5-4B & $+0.052\%$ & 6 \\
\bottomrule
\end{tabularx}
\par\vspace{5pt}
{\raggedright\scriptsize Mean BiHPWL reduction over seven designs, relative to each design's best classical initializer. Each method selects its own best-of-four; higher is better.\par}
\end{inlinetable}

Table~\ref{tab:best4-summary} instead compares best-of-four quality against KaHyPar and SpecPart, complementing the mechanism controls in Table~\ref{tab:selector-phce}. It uses the same final-legalization cap per initializer and shared best-classical reference. EvoPart-Agent has the highest mean gain among these refinement baselines.

Without EvoPart-Agent-specific training, Qwen3.5-4B~\cite{qwen2026model} exceeds Opus~5 in pairwise gain ($0.863\%$ versus $0.511\%$), but yields only $0.052\%$ best-of-four gain. This motivates post-training local models for EvoPart-Agent: trajectory fine-tuning followed by physical-feedback reinforcement learning, supported by Megatron-LM~\cite{shoeybi2019megatron}, verl~\cite{sheng2025hybridflow}, and vLLM~\cite{kwon2023vllm}. The goal is API-comparable held-out quality and on-premises deployment for semiconductor companies, keeping proprietary netlists and physical feedback within enterprise infrastructure to meet design-data confidentiality requirements.

\subsection{Post-Route Quality}
Table~\ref{tab:f3-current} evaluates implementations after detailed routing. For best-of-four portfolios, EvoPart-Agent improves routed wirelength, WNS, and TNS by $0.729\%$, $5.627\%$, and $11.528\%$ on average relative to initial partitions. These results show improvements in both placement-stage BiHPWL and post-route quality.

\begin{inlinetable}
\centering
\caption{Post-route quality of best-of-four portfolios.}
\label{tab:f3-current}
\fontsize{8}{9}\selectfont
\renewcommand{\arraystretch}{1.0}
\setlength{\tabcolsep}{3pt}
\begin{tabularx}{\columnwidth}{@{}>{\raggedright\arraybackslash}Xccc@{}}
\toprule
Method & $\bar r_{\mathrm{RWL}}$ & $\bar r_{\mathrm{WNS}}$ & $\bar r_{\mathrm{TNS}}$ \\
\midrule
EvoPart-Agent & $\mathbf{+0.729\%}$ & $\mathbf{+5.627\%}$ & $\mathbf{+11.528\%}$ \\
SpecPart (clustered) & $+0.285\%$ & $+4.589\%$ & $+4.291\%$ \\
KaHyPar refinement & $-0.069\%$ & $+2.394\%$ & $+3.684\%$ \\
\bottomrule
\end{tabularx}
\par\vspace{5pt}

{\raggedright\scriptsize $\bar r$ is the seven-design mean percentage improvement, normalized by the absolute initial value: lower RWL and higher WNS/TNS are better. RWL: routed wirelength; WNS/TNS: worst/total negative slack. Bold marks the best mean. Retained solutions contribute zero.\par}
\end{inlinetable}

\section{Conclusions}
In this paper, we propose EvoPart-Agent for 3D IC partitioning, combining design-specific expert adaptation, multi-fidelity physical feedback, and legal fallback retention. Across seven designs, it improves mean BiHPWL over the evaluated controls and refinement baselines; best-of-four portfolios also improve routed wirelength, WNS, and TNS. Future work will test broader 3D-IC technologies and benchmarks and evaluate cross-design reuse of independently validated rules.

\par\vfilneg\newpage
\clearpage
\raggedbottom
\providecommand{\BIBdecl}{}
\renewcommand{\BIBdecl}{\setlength{\itemsep}{2pt plus 1pt}\interlinepenalty=10000}
\IEEEtriggeratref{22}
\IEEEtriggercmd{\par\vfilneg\newpage}
\let\originalbibitem\bibitem
\renewcommand{\bibitem}[1]{\originalbibitem{#1}%
  \def\currentbibkey{#1}\def\compactbibkey{liao2024bistratal}%
  \ifx\currentbibkey\compactbibkey\looseness=-1\fi
  \def\compactbibkey{shiopen3dbench}%
  \ifx\currentbibkey\compactbibkey\looseness=-1\fi
  \def\compactbibkey{yao2025evoplace}%
  \ifx\currentbibkey\compactbibkey\looseness=-1\fi}
\bibliographystyle{IEEEtran}
\bibliography{references}
\par\vskip-\lastskip\vfilneg\newpage

\end{document}